\documentclass[sigconf,10pt,nonacm]{acmart}
\newcommand{\entropyName}{entropy-shaping}
\newcommand{\eBPFName}{EERS}
\newcommand{\vpnName}{VERS}

\usepackage{xspace} 
\usepackage{algorithm} 
\usepackage[noend]{algpseudocode}
\usepackage{hyperref}
\usepackage{graphicx}
\usepackage{cleveref}
\usepackage{booktabs}

\crefformat{section}{§#2#1#3} 
\crefformat{subsection}{§#2#1#3}

\algrenewcommand\algorithmicrequire{\textbf{Input:}}
\algrenewcommand\algorithmicensure{\textbf{Output:}}

\title{Application-Independent Circuits Protection Against Website Fingerprinting}

\author{Dheekshith Mekala}
\affiliation{\institution{\textit{Rutgers University}}\country{}}

\author{Chuxu Song}
\affiliation{\institution{\textit{Rutgers University}}\country{}}

\author{Richard P. Martin}
\affiliation{\institution{\textit{Rutgers University}}\country{}}

\begin{document}
\begin{abstract} 

Modern website fingerprinting (WF) classifiers can infer the websites users visit with high accuracy. Recent work argues that WF defenses belong in the host network stack, below the browser. We argue that kernel network traffic control approaches are insufficient because these mechanisms only transform packets the application already sends via pads and delays. They do not transmit when the application is quiet so bursts and idle gaps can still be learned by a machine learning classifier. Constant-rate defenses such as BuFLO and Tamaraw avoid many gaps, but defend individual page loads and must detect where pages begin and end, an assumption incompatible with the modern web and seamless WF attacks. In addition, inter-page gaps remain visible. Our approach instead maintains an \emph{application-independent circuit}: a fixed-size, fixed-rate channel held for the entire session, with authenticated chaff filling idle slots and no notion of page boundaries. We realized privacy enhancing circuits with two implementations: EERS, an in-kernel eBPF system that pads and paces packets with a strict leaky-bucket scheduler, and VERS, a user-space VPN tunnel that maintains the circuit. We found that against an adaptive classifier, packet-triggered shaping alone reduces accuracy only from $93.2\%$ to $85.8\%$ even with sizes and gaps both normalized, whereas our circuit approach reduces it to a $5.0\%$ random-guessing baseline across 20 websites. We measured the circuit's cost as a workload-independent 24~Mbps per direction, enough for two or three protected streams on a median U.S. uplink. We conclude that the open problem in WF defense is no longer how to perturb packets, but when to activate a circuit, at what rate, and how to share its cover traffic.

\end{abstract}

\begin{teaserfigure}
\noindent\makebox[\textwidth][c]{%
\begin{tabular}{c}
Rutgers University Department of Computer Science Technical Report DCS-TR-766\\
December 2026
\end{tabular}}
\end{teaserfigure}

\maketitle
\section{Introduction}

Website fingerprinting (WF) has emerged as a significant privacy threat in which a passive adversary can identify a user's web destination from encrypted traffic alone. The attacker observes only packet sizes, timings, and directions, which a classifier maps to a destination label (or an ``open-world'' label for unmonitored sites)~\cite{tor_wang,sirinamdf2018,varcnn}. Because each site's page structure and object sizes induce distinctive event patterns, WF is best understood as a systems-level side channel, one that modern deep-learning classifiers exploit with near-perfect closed-world accuracy. 

Most existing defenses attempt to disguise these patterns above the transport layer, where their effects are later reshaped by the network stack. An application-layer defense may thus intend to emit one traffic pattern while the network stack exposes another, optimizing an abstraction the adversary never sees. Recent work reaches the same diagnosis and argues that packet-sequence obfuscation belongs inside the host's operating system networking stack, where decisions about packet sizes and scheduling are actually made~\cite{10.1145/3772356.3772428}. We take this premise as our starting point, but argue that relocation is not enough. The primitives most readily available in the networking stack, such as padding individual packets and randomizing their timing or boundaries, are packet-triggered. However, a key limitation of per-packet modifications is that they do not eliminate learnable traffic gaps without making the higher-level application unusable because of too much added latency. We instead propose layering existing traffic onto a specialized privacy circuit. We use the term ``circuit'' in the sense of a reserved channel that is occupied whether or not data flows, not in the sense of a Tor circuit.
BuFLO~\cite{dyer2012peek} first demonstrated the strength of this approach by sending fixed-size cells on a fixed clock, and CS-BuFLO~\cite{cai2014cs} and Tamaraw~\cite{cai2014systematic} later reduced its overhead. These defenses, however, treat the page load as the defended unit, requiring knowledge of page boundaries to start and stop padding, and they have largely been evaluated by simulating the defense over collected traces. That assumption no longer holds on the modern web, where single-page applications~\cite{mesbah2007singlepage}, lazy loading~\cite{whatwg2026htmlstandard}, and infinite scroll blur page boundaries, and where recent attacks classify arbitrary windows of a continuous stream~\cite{song2024seamless} and untangle multi-tab sessions~\cite{deng2023ares,tmwf}. Our circuit is instead defined over the session rather than the page; it has no notion of where one page ends and the next begins, and it runs at the network layer beneath unmodified applications.

We frame our approach in terms of \emph{network entropy}: attacker-visible variability in packet size, inter-packet delay, and direction. A defense can reduce classification accuracy by shifting these distributions away from those seen during training. However, when classifiers train directly on defended traces, the gains are modest~\cite{sirinamdf2018,mathews2023sok}, suggesting that they learn new correlations among the transformed features. A constant-rate stream instead reduces the entropy to zero, eliminating these channels in principle, but at the cost of sustained bandwidth overhead. When sufficient capacity is available, this overhead has little effect on page-load performance. Clearly, entropy can be driven to zero, but raises the question of how far a practical system can reduce it before the resulting overhead becomes prohibitive, and which trace dimensions each class of defense can realistically reach.

To answer these questions, we built two implementations and evaluated them under a common workload and an adaptive attacker. EERS is an in-kernel, in-path eBPF system: it intercepts eligible IPv4/TCP packets, pads them with randomized bytes, updates the affected header fields exactly as a real packet would, and releases them through a strict leaky-bucket scheduler, while the peer strips the padding and restores the original packet. It represents the strongest form of packet-triggered, stack-level shaping. VERS is a user-space VPN tunnel, analogous to WireGuard~\cite{donenfeld2017wireguard}, that maintains an application-independent circuit for the entire session: it emits fixed-size encrypted records on a fixed schedule and sends authenticated chaff whenever no real packet is queued. Because chaff flows in both directions on the same schedule, the circuit also conceals direction. Neither system requires changes to browsers or servers, and both run on live web traffic from real websites.

Our results show that the transmission trigger is the primary feature used for classification accuracy. Against a CNN classifier retrained on defended traces, packet-triggered shaping, with packet sizes fixed to the MTU and sub-millisecond gaps eliminated, reduces closed-world accuracy over 20 websites only from $93.2\%$ to $85.8\%$, and no pacing threshold we tested approaches chance. The circuit reduces accuracy to $5.0\%$, which is the random-guessing baseline. Its bandwidth cost, however, is independent of the workload. EERS inflates byte volume by up to $5.33\times$ on the worst-case site, but costs nothing while the user is idle. 

Prior work has focused on how to perturb packets to reduce classification accuracy. However, our results suggest that no packet-triggered perturbation can be sufficient with acceptable performance. Circuits provide perfect protection, but add substantial bandwidth demands. The remaining challenges are systems problems: deciding when a circuit should be active, selecting its rate to match the privacy risk of the traffic it carries, and sharing cover traffic across flows or users so that its cost is amortized rather than paid by each user alone.

This paper makes the following contributions:
\begin{itemize}
    \item We identify the transmission trigger, rather than where a defense runs or how it perturbs packets, as the property that determines residual WF leakage, and accordingly defend the whole session rather than individual page loads (\cref{sec:related-work}, \cref{sec:system-design}).
    \item We design and implement two systems to evaluate accuracy vs performance tradeoffs: a packet-triggered eBPF shaper (EERS) and a schedule-triggered circuit (VERS), both transparent to unmodified applications (\cref{sec:system-design}).
    \item We show, against an adaptive attacker, that collapsing size and timing variability alone leaves most of the WF signal intact (\cref{sec:fingerprinting-accuracy}).
    \item We quantify the privacy--performance--bandwidth trade-off in deployment terms, including page-load slowdown, bandwidth inflation, and the number of protected streams a typical access link can sustain, so that users and operators can decide when a circuit is worth its cost (\cref{sec:website-performance}, \cref{sec:bandwidth-inflation}).
\end{itemize}

\section{Related Work} \label{sec:related-work}
We organize prior work by what triggers a transmission, since this property, more than the attack model or the point of deployment, determines how much of a trace a defense can hide.

\paragraph{Attacks without page boundaries:}
Modern classifiers have outgrown the hand-crafted features and small closed worlds of early work~\cite{panchenko2011website,hayes2016kfingerprinting}. Deep CNN models operating directly on packet sequences achieve near-perfect closed-world accuracy~\cite{sirinamdf2018,varcnn,tiktok}, and recent attacks no longer require a cleanly segmented page trace. Song et al. classify websites from the sizes and jitter of any 500 contiguous packets in a TCP stream with over 90\% accuracy~\cite{song2024seamless}, and ARES recovers target sites from noisy multi-tab sessions through multi-label transformer classification~\cite{deng2023ares}. Any defense that activates only around page loads leaves the remaining traffic exposed to such attacks.

\paragraph{Adding Randomization:}
Lightweight defenses add or reshape traffic while still letting real packets leave when the application sends them. WTF-PAD fills statistically unlikely gaps with dummy packets~\cite{juarez2016wtfpad}, FRONT injects randomized dummy traffic concentrated at the start of a trace~\cite{gong2020zero}, and splitting defenses such as TrafficSliver spread a page across several paths~\cite{trafficsliver2020}. Because real demand remains visible, adaptive classifiers recover much of the signal. Mathews et al. re-evaluated nine efficient defenses against adaptive deep-learning attacks and found most of them far weaker than claimed, even under favorable conditions of page-segmented traces and reduced web functionality~\cite{mathews2023sok}. Their strongest results relied either on rigid regularization or on splitting traffic across paths that an observer may be able to correlate. Our evaluation in \cref{sec:fingerprinting-accuracy} reaches a consistent conclusion from inside the host stack, where normalizing the size and timing of real packets leaves most of the signal intact.

\paragraph{Timing and Size Regularization:}
A second lineage replaces demand with a schedule. BuFLO transmits fixed-size records at fixed intervals and fills empty slots with dummy data, reducing accuracy on 128 pages to 5\% at a severe bandwidth and latency cost~\cite{dyer2012peek}. CS-BuFLO adds congestion sensitivity and rate adaptation~\cite{cai2014cs}, Tamaraw regulates each direction independently and pads trace lengths to fixed multiples for a provably better security--overhead trade-off~\cite{cai2014systematic}, and DynaFlow adjusts inter-packet intervals dynamically for roughly 40\% lower overhead at comparable security~\cite{lu2018dynaflow}. RegulaTor and Surakav push efficiency further by shaping the schedule around observed burst structure~\cite{holland2022regulator,gong2022surakav}. All of these scope their schedule to a page load. Our circuit keeps the schedule but holds it for the whole session.

\paragraph{Position in the Network:}
Defenses have been deployed at many layers, including server-side padding of web objects~\cite{cherubin2017alpaca}, Tor's circuit-padding framework~\cite{torpaddingspec}, and the QUIC client~\cite{smith2022qcsd}. Each choice determines which packets the defense can actually control. Recent work argues that obfuscation belongs in the host network stack, where final packet decisions are made, and shapes traffic there through padding and pacing~\cite{10.1145/3772356.3772428}. EERS follows this placement. VERS also sits below the application, but at a tunnel endpoint that can originate traffic of its own, which a stack-level hook on existing packets cannot do.

\paragraph{Adding and Mixing Cover traffic:}
Constant-rate cover traffic is well established in anonymity systems. Mix networks such as Loopix and Nym send dummy messages on Poisson schedules to hide communication patterns among many users~\cite{piotrowska2017loopix,diaz2021nym}. These systems assume a multi-hop overlay and a large user population. We instead ask how much of this protection a single-hop, application-transparent tunnel can deliver against WF, and at what bandwidth cost. Sharing cover traffic across users, as mix networks do, is one of the directions we raise in \cref{sec:discussion}.

\section{System Design} \label{sec:system-design}

We now present the architecture of our two systems. \textbf{\eBPFName} (\textbf{eBPF}-based \textbf{E}ntropy \textbf{R}eduction \textbf{S}ystem) pads packets to a uniform size and releases them through a leaky-bucket scheduler, but does not generate additional traffic. \textbf{\vpnName} (\textbf{V}PN-based \textbf{E}ntropy \textbf{R}eduction \textbf{S}ystem) implements a constant-rate, fixed-size design in a custom user-space VPN tunnel and emits chaff packets whenever no real packet is available.
 
    \subsection{Design Goals}
    \textbf{1. Reduce WF leakage by making the trace indistinguishable.}
The primary defense against WF attacks, theoretically in an ideal scenario, is to render traces generated by different websites essentially indistinguishable to the adversary, thereby driving observable leakage toward zero. Hence, our goal is not to scramble traffic randomly but to systematically and precisely shape specific leakage channels, such as size and time entropy. We treat packet direction as a residual leakage channel, and in our more robust user-space VPN design, the injection of chaff packets in both directions naturally obscures this residual entropy alongside timing.

\textbf{2. Easy deployability.}
Due to the inability to measure the real-world impact of WF attacks, there isn't sufficient incentive for network administrators to adopt external WF defense solutions that necessitate modifications to browsers, web servers, TLS libraries, or how pages load. A practical defense should therefore operate below the application, either within the host network stack or at the tunnel layer, with minimal deployment overhead. This design choice makes the defense transparent to existing encrypted web traffic and allows the same mechanism to protect any application traffic that uses IPv4/TCP. Our \entropyName{} is designed with this constraint in mind: all experiments run on commodity hardware and require no specialized network devices, making the deployment model closer to a host-side or tunnel-side configuration change than an application redesign. 

\textbf{3. Preserving protocol and end-to-end semantics.}
Packet transformation must not violate the semantics of the underlying connection. In the kernel design, any in-path mutation must produce a syntactically valid IPv4/TCP packet and must preserve the state observed by the endpoints after the transformation is reversed. This requires coordinated updates to packet length, payload, sequence and acknowledgment behavior, and checksum state. In contrast, the tunnel design protects native transport semantics by encapsulating the original packet and applying shaping only to the outer tunnel record. Across both designs, we treat traffic shaping as a reversible transformation in which the adversary observes a reshaped trace while the endpoints continue to exchange valid IPv4/TCP traffic.

\textbf{4. Making the impact of privacy quantifiable.}
Entropy reduction is not free. Padding increases bandwidth, fixed-rate pacing can increase latency, and chaff packets consume capacity even when no useful data is sent. The system is therefore designed not only to reduce fingerprinting accuracy but also to expose the marginal cost of each reduction step in terms of bandwidth inflation and page-load performance.

    \subsection{Deployment Assumptions and Limitations}
    \label{subsec:deployment-assumptions-limitations}
    Our systems support two deployment modes, depending on administrative control over the destination infrastructure.

\emph{Web-server-assisted deployment} (WAD): The ideal mode places entropy-shaping endpoints directly on the client and web server. The network path observes the transformed traffic, while the server-side endpoint restores packets before delivery to the local TCP/IP stack. WAD is the primary design target because it avoids an intermediate relay and preserves the direct client-server path.\footnote{WAD requires a more robust encryption layer, as eBPF alone can't provide it due to verifier limitations.} In this mode, \eBPFName{} switches its ingress program to the eXpress Data Path (XDP), the earliest practical ingress hook, avoiding the socket buffer (skb) allocation and helper overhead of Linux Traffic Control (TC)~\cite{hoilandjorgensen2018xdp}. 

\emph{Proxy-assisted deployment} (PAD): PAD supports experiments against existing websites by using a cooperating proxy as the restoration endpoint. The proxy strips padding or tunnel encapsulation, reconstructs the original IPv4/TCP packet stream, and forwards it to the destination server. Unlike an HTTP proxy, it does not terminate the browser's TCP connection or create a separate server-side connection. It acts as a forwarding middlebox. In \eBPFName{}, forwarding occurs through WireGuard's \texttt{wg0} interface. \eBPFName{} transforms the inner IPv4/TCP packets before WireGuard encapsulates them, so the adversary observes only outer UDP packets, which still carry the shaping. WireGuard adds a fixed 60 bytes of IPv4, UDP, and tunnel overhead to every packet, so an inner packet padded to the 1440-byte MTU of \texttt{wg0} leaves the host as a 1500-byte outer packet. Pacing is enforced by an ETF qdisc on \texttt{wg0}, before encapsulation, and the outer packets inherit this spacing because WireGuard encapsulates each packet as it arrives. WireGuard's own padding, which only rounds the inner packet up to a multiple of 16 bytes, is far too coarse to hide packet sizes by itself. The proxy forwards packets from the tunnel interface to the external interface and uses NAT for Internet reachability, so the server observes the proxy/NAT address rather than the client's original address. In this setting, the adversary observes the client--proxy link, since the proxy-to-server path carries the original, unpadded traffic.

PAD is primarily an evaluation convenience for experiments where we do not control the destination servers. Unless otherwise stated, our experiments use PAD, as real websites do not expose deployable server-side endpoints.

\textbf{1. Segmentation and offload limitations.} We disable TSO/GSO and LRO/GRO during measurement because these offloads can change the packet sizes and timing visible at eBPF hooks or the VPN tunnel~\cite{linux2026segmentationoffloads}. We also disable checksum offload for \eBPFName{} because it explicitly repairs IPv4/TCP checksums after padding and stripping~\cite{linux2026checksumoffloads}. Integrating hardware offloads directly requires engineering effort rather than a change to the entropy-shaping model, and we leave this integration to future work. In our measurements, disabling TSO/GSO had little effect on page-load time.

\textbf{2. Packet pacing.} Both systems use the \emph{Earliest TxTime First} (ETF) qdisc~\cite{sanchezpalencia2018etf} for egress packet scheduling. We use \texttt{mqprio} to steer shaped traffic into a dedicated pacing queue and assign ETF transmit timestamps in the \texttt{CLOCK\_TAI} time domain.

\textbf{3. Experiment scope.} Our research focuses exclusively on IPv4 traffic. We do not address IPv6, QUIC, DNS fingerprinting, or all possible side channels. This scope is deliberate. 

Even under a strict timing grid, packets accumulate unavoidable propagation and queuing artifacts after leaving the host. Eliminating this on-path variation would require control of the entire network path, which is unrealistic.

\textbf{4. MTU assumptions.} The real-world implementation of \eBPFName{} relies on probing the configured PMTU of the connection, dynamically adjusting to be in sync with the stack as it updates its PMTU during the connection while also adjusting its padding capacity in response to network congestion. Although it may leak very little information, it is compulsory in the ever-changing dynamics of the network to maintain the connection. For the sake of reproducibility in this research, we use the fixed-PMTU version of EERS.

\textbf{5. Padding bytes.} Neither system modifies the application payload. Padding is appended after it and removed by the peer. In both evaluated configurations, the padding is encrypted before it leaves the host, by WireGuard for \eBPFName{} and by the tunnel's authenticated encryption for \vpnName{}. Its content is therefore never visible to the observer. \eBPFName{} nonetheless draws its padding from a buffer filled by the kernel's cryptographic random number generator and refreshed every 10 seconds (\cref{subsec:ebpf}), and it starts each packet's padding at a random offset in that buffer (Algorithm~\ref{alg:ebpf-code}). This prevents repeated byte patterns whenever padded packets travel without an outer encryption layer, as in WAD. \vpnName{} uses a fast non-cryptographic generator, since its padding is always encrypted.

    \subsection{eBPF Packet Transformation}
    \eBPFName{} is split into two components based on where it attaches. The egress component applies the \entropyName{} transformation before packets leave the endpoint, while the ingress component performs the inverse operation, restoring packets before they reach the local IP/TCP stack. In \hyperref[subsec:deployment-assumptions-limitations]{PAD}, both components attach as TC hooks which expose a full skb late enough on egress and early enough on ingress to read complete IPv4/TCP headers.\footnote{TC is the earliest practical hook on ingress for PAD only. An XDP program attached to the physical ingress interface runs before tunnel decapsulation and observes only the outer UDP tunnel packet, not the inner TCP packet that \eBPFName{} transforms.} This placement is intentional because the transformation depends on specific TCP semantics, which, when incomplete, will break the system. 

\begin{algorithm}[t]
\footnotesize
\caption{\eBPFName{} egress transformation}
\label{alg:ebpf-code}
\begin{algorithmic}[1]
\Require Packet $p$, random padding buffer $R$
\Ensure Transformed packet $p$, or drop

\Procedure{EgressTransform}{$p$}
    \If{$p$ is not IPv4/TCP}
        \State \Return $p$
    \EndIf
    \State Parse IPv4 and TCP headers
    \If{$p$ is malformed}
        \State \textbf{drop} $p$
    \EndIf
    \State Assign packet to ETF qdisc pacing schedule
    \If{$p$ is \texttt{SYN}/\texttt{FIN}/\texttt{RST} traffic}
        \State \Return $p$ \Comment{forwarded unchanged, paced only}
    \EndIf
    \State $M \gets$ path MTU lookup \Comment{preconfigured in fixed version}
    \State $L \gets$ IPv4 total length of $p$
    \State $B \gets \max(0, M - L)$ \Comment{padding budget}
    \State Transform TCP \texttt{SEQ} number
    \If{\texttt{ACK} flag is set}
        \State Transform TCP \texttt{ACK} number
    \EndIf
    \If{$B < 4$}
        \State Repair TCP checksum for \texttt{SEQ}/\texttt{ACK} transformation
        \State \Return $p$
    \EndIf
    \State Extend packet tail by $B$ bytes
    \State Write $B-4$ bytes from $R$ into the new tail region
    \State Write encrypted trailer $\langle\texttt{MAGIC}, B\rangle$
    \State Update IPv4 total length to $L+B$
    \State Repair IPv4 checksum
    \State Repair TCP checksum for padding and trailer, pseudo-header length, \texttt{SEQ}/\texttt{ACK} transformation
    \State \Return transformed $p$
\EndProcedure
\end{algorithmic}
\end{algorithm}

\begin{algorithm}[t]
\footnotesize
\caption{\eBPFName{} ingress restoration}
\label{alg:ebpf-ingress}
\begin{algorithmic}[1]
\Require Packet $p$
\Ensure Restored packet $p$, or drop

\Procedure{IngressRestore}{$p$}
    \If{$p$ is not IPv4/TCP}
        \State \Return $p$
    \EndIf
    \State Parse IPv4 and TCP headers
    \If{$p$ is malformed}
        \State \textbf{drop} $p$
    \EndIf
    \State Advance shared ETF pacing state
    \If{$p$ is \texttt{SYN}/\texttt{FIN}/\texttt{RST} traffic}
        \State \Return $p$ \Comment{passed unchanged}
    \EndIf
    \State $L' \gets$ modified IPv4 total length of $p$
    \State Reverse TCP \texttt{SEQ} number transformation
    \If{\texttt{ACK} flag is set}
        \State Reverse TCP \texttt{ACK} number transformation
    \EndIf
    \State Read and decode last 4-byte trailer of $p$
    \If{trailer \texttt{MAGIC} is absent}
        \State Repair TCP checksum for \texttt{SEQ}/\texttt{ACK} restoration
        \State \Return $p$
    \EndIf
    \State Extract padding length $B$ from trailer
    \If{$B < 4$ or $B > L'$}
        \State \textbf{drop} $p$ \Comment{invalid trailer}
    \EndIf
    \State Copy padded tail bytes for checksum repair
    \State Shrink packet tail by $B$ bytes
    \State Restore original IPv4 total length $L' - B$
    \State Repair IPv4 checksum
    \State Repair TCP checksum for removed padding and trailer, pseudo-header length, \texttt{SEQ}/\texttt{ACK} restoration
    \State \Return restored $p$
\EndProcedure
\end{algorithmic}
\end{algorithm}

On egress, \eBPFName{} parses the IPv4 and TCP headers and assigns the packet to the pacing slot. Connection-control segments (\texttt{SYN}, \texttt{FIN}, \texttt{RST}) are forwarded unchanged and malformed packets are dropped. For the rest, it obfuscates the TCP \texttt{SEQ} field (and \texttt{ACK}, when the flag is set) and computes a padding budget $B = max(0,M - L)$ from the path MTU $M$ and the packet's current length $L$. When $B \geq 4$, it extends the packet tail by $B$ bytes, fills $B - 4$ of them with padding bytes, appends a four-byte encrypted trailer, updates the IPv4 total length, and repairs both checksums. When too little room remains $(B < 4)$, the packet still carries the \texttt{SEQ}/\texttt{ACK} obfuscation and only the TCP checksum is repaired. Ingress reverses this by undoing the \texttt{SEQ}/\texttt{ACK} transform and, when a trailer is present, strips the padding it describes and restores the original length, repairing the checksums in either case before handing the packet to the stack.

The trailer is a 32-bit field 
\[
\texttt{[ magic:16 \;|\; pad\_len:16 ]},
\]
encrypted with a lightweight RC5 cipher~\cite{rivest1995rc5} so the ingress hook can recognize transformed packets and remove the artificial tail. The same cipher transforms the \texttt{SEQ}/\texttt{ACK} fields\footnote{Earlier iterations of \eBPFName{} maintained explicit SEQ/ACK translation state using eBPF maps. However, this added per-packet lookup and update overhead, betraying the low overhead of a kernel-level design. It also had a minor impact on page-load latency. With the current design, we prevent the attacker from directly exploiting these fields while avoiding the cost of maintaining per-flow translation state. We restrict this transform to the  \texttt{SEQ}/ \texttt{ACK} fields, as applying it broadly to additional header fields would incur disproportionate per-packet overhead relative to the leakage it removes.} because sequence and acknowledgment numbers advance by the true payload length, so without the transform the padding could be undone by subtracting consecutive  \texttt{SEQ} values. We chose RC5 for its small footprint, which keeps the added logic within the eBPF verifier's limits. Algorithms~\ref{alg:ebpf-code} and~\ref{alg:ebpf-ingress} summarize the egress and ingress paths.

\eBPFName{} uses ETF to enforce a minimum spacing $\alpha$ between transmissions, which we call its pacing interval. The egress component stamps outgoing packets while the ingress component advances the same pacing state on arrival, so an egress send never fires immediately after ingress activity, and both directions stay spaced at the endpoint. This smooths bursts and regularizes the timing of packets already in the stack, but because the kernel component cannot synthesize chaff, idle gaps between bursts remain. Padding bytes are sourced from a BPF map populated by a user-space loader with CSPRNG-generated data (\texttt{getrandom}~\cite{linux2026getrandom}) and refreshed every 10 seconds. 

    \label{subsec:ebpf}
    \subsection{Custom L3 VPN Tunnel}
    \vpnName{} implements \entropyName{} as a user-space L3 tunnel. Each endpoint creates a TUN interface, \texttt{tun0}, and routes the host's IPv4 traffic through it~\cite{linux2026tuntap}. Packets the host writes to \texttt{tun0} are encapsulated into UDP tunnel records, and authenticated records arriving from the peer are decoded and written back to \texttt{tun0}, so the host stack processes them normally, as with WireGuard. Unlike \eBPFName{}, which forwards \texttt{SYN}, \texttt{FIN}, and \texttt{RST} segments without padding, \vpnName{} carries every packet, including connection control, inside an identical record.

Every record carries either a real packet or chaff as a fixed-size inner blob
\[
\texttt{[ magic:16 | len:16 | inner packet | padding ]},
\]
where \texttt{magic} distinguishes real packets from chaff and \texttt{len} stores the length of the original IPv4 packet. The blob is padded to $M$ bytes, then authenticated and encrypted with ChaCha20-Poly1305~\cite{libsodium2026originalchacha}, using a WireGuard-like header as associated data.\footnote{\vpnName{} uses the original ChaCha20-Poly1305 construction with a 64-bit nonce, whereas WireGuard uses the IETF variant with a 96-bit nonce.} The nonce advances with every transmission, including chaff, so a single precomputed chaff blob can be reused while no two records are identical on the wire. Padding is generated inline with \texttt{xoshiro256**}~\cite{blackman2021scrambled}, a fast non-cryptographic generator that suffices here because the padding is always encrypted.

\vpnName{} fixes $M$ in advance rather than following path-MTU changes, since a record size that varies over a session would itself be observable. We choose $M$ so that the outer packet fits within the path MTU after accounting for the IPv4, UDP, tunnel header, and authentication tag overheads ($20 + 8 + 16 + 16$ bytes). With $M = 1440$, every record leaves the host as a 1500-byte IPv4 packet. We set the MTU of \texttt{tun0} to $M - 4$ so that every packet fits in a single record.

\begin{algorithm}[t]
\footnotesize
\caption{\vpnName{} transmit path}
\label{alg:vpn-code}
\begin{algorithmic}[1]
\Require TUN interface $T$, UDP socket $S$, record size $M$, interval $\Delta$, guard $g$
\Ensure One encrypted record per interval once the session is active
\State Initialize ring buffer $Q$
\State $c \gets \langle\texttt{CHAFF\_MAGIC}, 0\rangle \parallel$ padding, padded to $M$
\State $t_{\text{next}} \gets 0$, session $\gets$ inactive
\State Configure $S$ with \texttt{SO\_TXTIME} on \texttt{CLOCK\_TAI}
\Statex
\Procedure{TunEgress}{$T$} \Comment{packets leaving the host}
    \While{$T$ is readable \textbf{and} $|Q| <$ capacity}
        \State Read IPv4 packet $p$ of length $L$ from $T$
        \State $b \gets \langle\texttt{PAD\_MAGIC}, L\rangle \parallel p \parallel$ padding, padded to $M$
        \State Enqueue $b$ into $Q$
    \EndWhile
\EndProcedure
\Statex
\Procedure{TimerTick}{} \Comment{\texttt{timerfd} event}
    \State $k \gets$ number of expirations read from \texttt{timerfd}
    \If{$t_{\text{next}} = 0$ \textbf{or} $t_{\text{next}} < \text{now}_{\text{TAI}} + g$}
        \State $t_{\text{next}} \gets \text{now}_{\text{TAI}} + g$
    \EndIf
    \If{$Q$ is nonempty}
        \State $b \gets$ dequeue head of $Q$
        \State session $\gets$ active
    \ElsIf{session is active}
        \State $b \gets c$ \Comment{chaff}
    \Else
        \State \Return \Comment{no pre-session chaff}
    \EndIf
    \State $h \gets$ WireGuard-like header with fresh nonce
    \State $b' \gets h \parallel \text{AEAD}(b)$ with $h$ as associated data
    \State Send $b'$ on $S$ with transmit time $t_{\text{next}}$
    \State $t_{\text{next}} \gets t_{\text{next}} + k\Delta$
\EndProcedure
\end{algorithmic}
\end{algorithm}

The key contrast with \eBPFName{} is that \vpnName{} holds a fixed transmit grid (Algorithm~\ref{alg:vpn-code}). At every interval $\Delta$, the tunnel emits exactly one record, a queued real packet if one is waiting and chaff otherwise, so its external behavior is independent of the application's instantaneous traffic. A \texttt{timerfd} expiration triggers each slot, but the departure time is set by ETF. Each record carries an absolute \texttt{CLOCK\_TAI} transmit time through \texttt{SCM\_TXTIME}, placed a small guard $g$ ahead of the current time~\cite{sanchezpalencia2018etf,linux2026timerfd}.\footnote{We do not use hardware ETF offload, which paces packets on the NIC itself for higher precision, because it depends on specialized hardware most users lack.} The grid is therefore insulated from jitter in the timer wakeup. When the process misses expirations because the CPU cannot service the interval in time, \vpnName{} advances the grid by the number of missed intervals instead of sending a burst. Such missed slots are the residual timing signal of \vpnName{}, and they depend on host load rather than on the traffic being carried. The grid also bounds throughput. Each slot carries at most $M - 4$ bytes of real traffic, about 23\,Mbps at $\Delta = 0.5$\,ms, and packets arriving faster than this wait in the queue.

On the receiving side, \vpnName{} first checks that each UDP payload has exactly the expected record length, then decrypts and authenticates it. Records that fail either check are dropped silently, without parsing and without a response, so the tunnel exposes nothing to scanning or tampering. Real packets are written to \texttt{tun0} using the length in the record header, and chaff is discarded. The server starts its grid differently from the client. Its timer is armed only after the first authenticated client record arrives, which lets it learn the client's current address and port in the manner of WireGuard's roaming and avoids sending cover traffic before a session exists. From then on, both directions emit chaff on their respective synchronized grids, reducing leakage due to asymmetric request-response timing.

    \label{subsec:vpn}

\section{Website Performance} \label{sec:website-performance}
We evaluate the performance cost of \entropyName{} by loading live websites from a client on a university Wi-Fi network, with an AWS EC2 instance serving as the PAD proxy. The baseline, \texttt{Standard}, loads each site directly without any tunnel or shaping. Three intermediate configurations isolate the cost of each layer. \texttt{wg0} forwards traffic through the WireGuard proxy without \entropyName{}, \texttt{eSet} additionally attaches the \eBPFName{} hooks without applying any defense, and \texttt{eSize} enables packet-size shaping alone without pacing. We then run \eBPFName{} and \vpnName{} at pacing intervals from 0.1 to 1.1\,ms, which set the minimum spacing $\alpha$ for \eBPFName{} and the grid interval $\Delta$ for \vpnName{}. In Figure~\ref{fig:performance-baseline}(b), \texttt{e}$x$ and \texttt{v}$x$ denote \eBPFName{} and \vpnName{} at an interval of $x$\,ms. We also include Tor~\cite{dingledine2004tor}, not as a direct architectural baseline but to contextualize the latency range users already tolerate for anonymity systems.

All page loads are driven through Puppeteer. Each load starts a fresh instance in incognito mode, with the cache disabled and cookies cleared, so every measurement resembles a first visit, and the defense experiences the full network behavior induced by the page. QUIC and IPv6 are disabled so that all traffic uses IPv4/TCP, the protocol scope of \eBPFName{}. We record page-load time as the Navigation Timing \texttt{duration}, from the start of navigation to the end of the \texttt{load} event. Each load ends when Puppeteer's \texttt{page.goto()} resolves on this event, after which the browser instance is closed. We load each website 100 times per configuration and report slowdown as the ratio of mean page-load time to that under \texttt{Standard}, aggregated across websites with the geometric mean.

Modern websites open many concurrent flows for HTML, scripts, images, fonts, analytics, advertisements, and third-party content. Our systems therefore shape the aggregate traffic of the entire page rather than a single connection. Both \eBPFName{} and \vpnName{} use one global pacing schedule instead of independent timing grids per flow, so concurrent flows compete for the same pacing budget, and the measured overhead reflects shaping a whole page load rather than an isolated TCP stream. Because the schedule allows at most one packet per interval, it also caps throughput at roughly 1500 bytes per interval, about 120\,Mbps at 0.1\,ms and 11\,Mbps at 1.1\,ms. This cap is the main reason slowdown grows with the pacing interval.

\begin{figure*}[t]
\centering
\includegraphics[width=\textwidth]{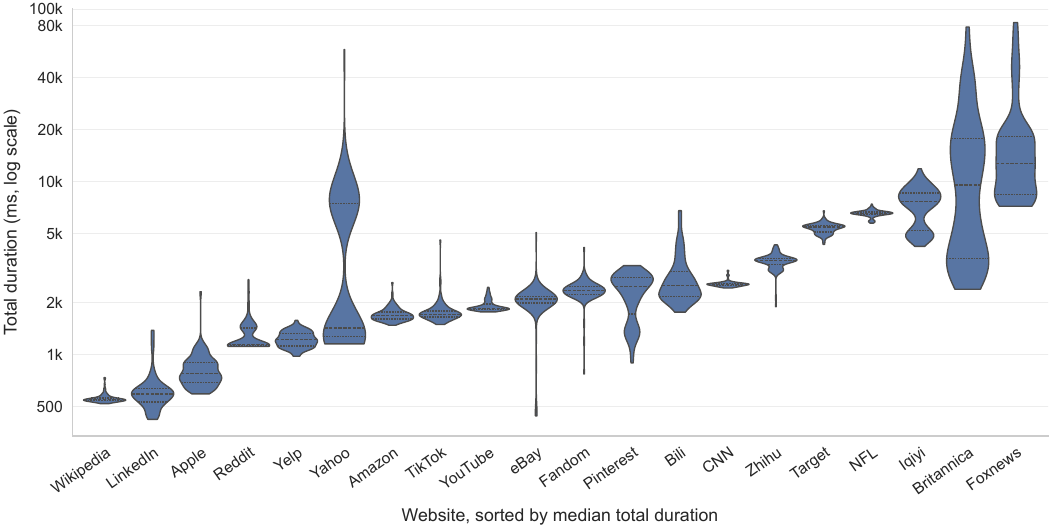}
\caption{Natural variability of page-load times under \texttt{Standard}, across repeated loads of each website, sorted by median duration. The vertical axis uses a logarithmic scale.}
\label{fig:violin-variance}
\end{figure*}

Full page-load measurements on real websites are inherently noisy because the set of transferred objects is not fixed. Advertisements, personalization, A/B tests, regional content, and third-party trackers change both the number and the size of fetched objects across visits. The effect is particularly noticeable for Tor and the tunneled configurations, where the exit location and apparent client network can influence which content is served. Figure~\ref{fig:violin-variance} shows this natural variability before any defense is applied. Some observed differences fall within the normal fluctuations of real web workloads, while others reflect consistent overhead from entropy shaping.

\begin{figure}[t]
\centering
\includegraphics[width=\columnwidth]{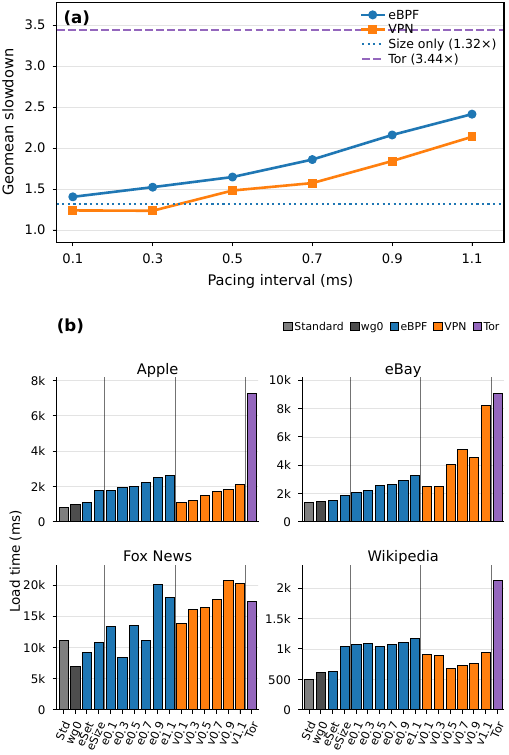}
\caption{Web performance cost of traffic shaping. In both panels, \texttt{eBPF} and \texttt{VPN} denote \eBPFName{} and \vpnName{}. (a)~Geometric-mean slowdown relative to \texttt{Standard} across all evaluated websites. (b)~Raw page-load times for four representative websites under every configuration, from \texttt{Standard} (\texttt{Std}) through Tor. \texttt{e}$x$ and \texttt{v}$x$ denote \eBPFName{} and \vpnName{} at a pacing interval of $x$\,ms.}

\label{fig:performance-baseline}
\end{figure}

Figure~\ref{fig:performance-baseline}(a) compares the geometric-mean slowdown of each configuration relative to \texttt{Standard}. The tunnel and the eBPF hooks themselves are essentially free, with \texttt{wg0} at $1.00\times$ and \texttt{eSet} at $1.01\times$, so the cost comes from shaping rather than from the infrastructure. Size shaping alone costs $1.32\times$. With pacing, slowdown rises with the interval, from $1.41\times$ at 0.1\,ms to $2.44\times$ at 1.1\,ms for \eBPFName{}, and from about $1.2\times$ to $2.15\times$ for \vpnName{}. Every configuration remains below Tor's $3.44\times$ in geometric mean. Although \vpnName{} runs in user space, it is faster than \eBPFName{} at every interval on average in our implementation. This should not be read as a general advantage of user-space tunneling over eBPF. It reflects the work each prototype performs. \eBPFName{} performs in-path packet surgery, including skb access, tail expansion, checksum repair, per-packet map lookups for pacing state and padding bytes, and the metadata updates required for reversible transformation, whereas \vpnName{} encapsulates already-formed packets into fixed-size encrypted records without modifying them. Overhead, therefore, depends not only on where an implementation executes but also on how invasive its transformation is.

Figure~\ref{fig:performance-baseline}(b) presents raw page-load times for four websites under every configuration, showing how the per-site cost of each layer compares with the variability in Figure~\ref{fig:violin-variance}.

Full page-load time also overstates what users experience, since much of it is spent on advertisements and background resources that compete for the same pacing budget after the page is already usable. We therefore also measure when \texttt{DOMContentLoaded} fires, in separate runs. Under every configuration, it fires within roughly the first quarter to third of the full page load. At a 1.1\,ms pacing interval, \eBPFName{} delays \texttt{DOMContentLoaded} to a geometric mean of 2.1\,s across websites, compared with 6.9\,s for the full load, and slows it by $2.19\times$ compared with $2.44\times$ for the full load. Users therefore see a page's main content well before the full load completes, and at the largest interval the added delay falls more heavily on late-loading resources than on the critical rendering path.

\section{Bandwidth Inflation} \label{sec:bandwidth-inflation}

\begin{table}[t]
\centering
\caption{Bandwidth inflation per website for the automated page loads of \cref{sec:website-performance}, with both systems at a 0.5\,ms pacing interval. Values are total transferred bytes in MB, and factors are normalized to \texttt{Standard}. \texttt{eBPF} and \texttt{VPN} denote \eBPFName{} and \vpnName{}. The last two rows give totals over all 20 websites and the median per-site factor.}
\label{tab:bandwidth-inflation}
\small
\setlength{\tabcolsep}{3.5pt}
\begin{tabular}{lrrrrr}
\toprule
\textbf{Site} & \textbf{Standard} & \textbf{eBPF} & \textbf{eBPF} & \textbf{VPN} & \textbf{VPN} \\
              & \textbf{MB}      & \textbf{MB}   & \textbf{factor} & \textbf{MB} & \textbf{factor} \\
\midrule
Amazon & 7.95 & 9.02 & $\times$1.1 & 64.92 & $\times$8.2 \\
Apple & 1.82 & 2.52 & $\times$1.4 & 23.00 & $\times$12.6 \\
Bilibili & 2.11 & 4.37 & $\times$2.1 & 30.19 & $\times$14.3 \\
Britannica & 9.25 & 20.42 & $\times$2.2 & 86.48 & $\times$9.4 \\
CNN & 38.34 & 45.17 & $\times$1.2 & 129.60 & $\times$3.4 \\
eBay & 5.51 & 7.32 & $\times$1.3 & 35.21 & $\times$6.4 \\
Fandom & 5.97 & 10.93 & $\times$1.8 & 60.61 & $\times$10.2 \\
Fox News & 20.27 & 28.59 & $\times$1.4 & 80.01 & $\times$3.9 \\
iQiyi & 16.45 & 37.39 & $\times$2.3 & 77.86 & $\times$4.7 \\
LinkedIn & 0.80 & 1.42 & $\times$1.8 & 22.04 & $\times$27.6 \\
NFL & 18.09 & 28.72 & $\times$1.6 & 88.40 & $\times$4.9 \\
Pinterest & 2.67 & 14.24 & $\times$5.3 & 56.30 & $\times$21.1 \\
Reddit & 0.78 & 1.48 & $\times$1.9 & 46.71 & $\times$59.9 \\
Target & 5.10 & 6.84 & $\times$1.3 & 100.61 & $\times$19.7 \\
TikTok & 2.95 & 5.26 & $\times$1.8 & 63.72 & $\times$21.6 \\
Wikipedia & 0.18 & 0.43 & $\times$2.4 & 22.52 & $\times$125.5 \\
Yahoo & 20.64 & 22.09 & $\times$1.1 & 81.68 & $\times$4.0 \\
Yelp & 0.98 & 4.91 & $\times$5.0 & 28.27 & $\times$28.7 \\
YouTube & 3.16 & 4.60 & $\times$1.5 & 42.88 & $\times$13.6 \\
Zhihu & 4.41 & 7.44 & $\times$1.7 & 56.06 & $\times$12.7 \\
\midrule
Total & 167.43 & 263.18 & $\times$1.57 & 1197.07 & $\times$7.15 \\
Median & -- & -- & $\times$1.73 & -- & $\times$12.66 \\
\bottomrule
\end{tabular}
\end{table}

To quantify the network cost of \entropyName{}, we measure bytes on the wire for the same 20-website workload used in \cref{sec:website-performance}, with both systems at a 0.5\,ms pacing interval ($\alpha = \Delta = 0.5$\,ms). For each website, we compute
\[
\text{inflation} =
\frac{\sum \text{IPv4 total lengths under the defense}}
{\sum \text{IPv4 total lengths under Standard}} .
\]
Table~\ref{tab:bandwidth-inflation} reports the result per website, together with totals and the median factor.

The two systems differ in what drives their cost. \eBPFName{} is traffic-proportional. Its overhead depends on the page's natural packet-size distribution, since large transfers that already emit near-MTU packets leave little room for padding, while pages dominated by small payloads, pure ACKs, and short object transfers incur more because each such packet is padded toward the MTU. Across websites, its inflation ranges from $1.07\times$ for Yahoo to $5.33\times$ for Pinterest. Its byte-weighted total is $1.57\times$, below the per-site median of $1.73\times$, because the heaviest pages consist mostly of near-MTU transfers that leave little room for padding.

\vpnName{} is traffic-independent by design. Once the session is active, it emits one 1500-byte record every pacing interval in each direction, whether the user is loading a page, reading one, or waiting on a server. Its rate is therefore $12/\Delta$\,Mbps per direction, from 120\,Mbps at 0.1\,ms to 10.9\,Mbps at 1.1\,ms. At 0.5\,ms, it consumes 24\,Mbps per direction, comparable to a high-quality 4K video stream. Because this cost does not shrink with the page, inflation is largest for the lightest pages. It reaches $125\times$ for Wikipedia but only $3.4\times$ for CNN, with a byte-weighted total of $7.15\times$ and a median of $12.66\times$.

These costs matter differently at the scale of a household link. Using Sandvine's 9.86\% Web category as a rough 2021 benchmark~\cite{sandvine2022networkinflation}, applying \eBPFName{} only to HTTP/HTTPS page loads would increase a subscriber's total byte volume by approximately 5.6\% on average, rising to 42.7\% under the $5.33\times$ per-site worst case. This estimate is workload-dependent, and protecting all eligible TLS-over-TCP traffic would cover a substantially larger volume. \vpnName{}'s cost, in contrast, is fixed per protected stream. At 0.5 and 0.7\,ms, it transmits approximately 24 and 17\,Mbps per direction. These rates are below the 308\,Mbps U.S. median fixed-broadband download rate, but the 56\,Mbps median upload rate limits a bidirectional deployment to roughly two or three simultaneous protected streams before accounting for ordinary traffic~\cite{ookla2026globalindex}. This workload-independent cost mirrors earlier constant-rate defenses such as BuFLO~\cite{dyer2012peek}, CS-BuFLO~\cite{cai2014cs}, and Tamaraw~\cite{cai2014systematic}, whose strong regularization also incurs substantial bandwidth overhead.

\begin{figure}[t]
    \centering
    \includegraphics[width=\columnwidth]{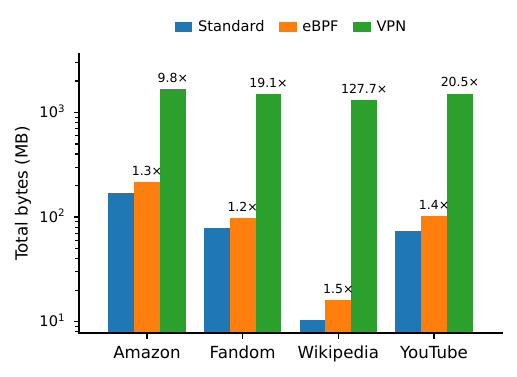}
    \caption{Bandwidth cost during interactive browsing of four websites at a 0.5\,ms pacing interval. \texttt{eBPF} and \texttt{VPN} denote \eBPFName{} and \vpnName{}. Labels above the bars give inflation relative to \texttt{Standard}.}
    \Description{Bar chart of total transferred bytes on a logarithmic scale for Amazon, Fandom, Wikipedia, and YouTube under Default, eBPF, and VPN. VPN bars are one to two orders of magnitude above Default, while eBPF bars stay close to Default.}
    \label{graph:bandwidth-inflation}
\end{figure}

Figure~\ref{graph:bandwidth-inflation} complements the automated workload with a short session of interactive browsing on four websites at a 0.5\,ms pacing interval. Its factors differ from those in Table~\ref{tab:bandwidth-inflation} for the same websites because the session follows the user's own navigation, which changes the mix of objects and packet sizes. \eBPFName{} still stays within a narrow range of $1.2\times$ to $1.5\times$, while \vpnName{} reaches $9.8\times$ to $127.7\times$, exceeding its automated factor on every website. Interactive sessions include pauses between page loads, during which \eBPFName{} sends nothing extra but \vpnName{} continues to emit chaff, so the gap between the two systems widens as users spend more time reading than loading.

\section{Fingerprinting Accuracy} \label{sec:fingerprinting-accuracy}
\subsection{Methodology}
We evaluate how much WF information remains under each defense against an adaptive attacker. The task is a 20-class closed world over the websites of \cref{sec:website-performance}, and we report top-1 accuracy. All of our traces are captured using \texttt{tcpdump} on the client's physical NIC. Because the NIC sees only the outer tunnel packets, the captures match what an on-path adversary between the client and the proxy observes in \hyperref[subsec:deployment-assumptions-limitations]{PAD}. Each classifier input contains the first 500 packets of a page load, encoded as aligned pairs of inter-packet time and packet size. Packet direction is not encoded, so the evaluation measures leakage through the unsigned size and timing representation only. We use a slightly modified version of WFNet-Base~\cite{song2024seamless}, with less layers, which we refer to as CNN4. For every configuration, training and test traces are defended in the same way, and a separate classifier is trained on them. The attacker therefore knows the defense and learns from defended traffic, rather than being trained only on undefended traces.

We compare three packet-triggered configurations with the complete circuit. The packet-triggered configurations are applied offline to traces of real, undefended page loads. They are controlled ablations of \eBPFName{} rather than captures of the eBPF implementation, which lets us separate the contributions of size and timing on identical underlying traffic. \emph{Size only} replaces every packet size with 1500 bytes, the outer IPv4 length of a padded \eBPFName{} packet. \emph{Time only} preserves packet sizes but floors each inter-packet interval $t_i$ at $\alpha = 1$\,ms, $t_i \leftarrow \max(t_i, \alpha)$. \emph{Leaky bucket} applies both. Together, these configurations represent the packet-triggered limit of traffic shaping. Every observed packet is made fixed-size and short gaps are regularized, but nothing is transmitted while the application is idle. \emph{Full circuit} is a live capture of \vpnName{} at $\Delta = $ 0.5\,ms, which emits one fixed-size encrypted record in every slot and sends chaff when no real packet is queued.


The ablations model the per-packet transformations that \eBPFName{} applies, but they differ from live \eBPFName{} traffic in two respects. First, they pad every packet, including the connection-control segments that \eBPFName{} leaves unpadded. In packet size, the ablated traces are therefore at least as well defended as live \eBPFName{} traces, and the size-only result is a best case for \eBPFName{}. Second, flooring each gap independently does not reproduce the delay a leaky bucket incurs during a burst, in which queued packets push later departures back and shorten the idle gap that follows. This difference can either hide or expose timing structure depending on the traffic. We therefore treat the ablation as an estimate of the information that packet-level normalization leaves behind, not as a direct measurement of \eBPFName{}.

\subsection{Results}
\begin{figure}[t] 
  \centering
  \includegraphics[width=0.9\columnwidth]{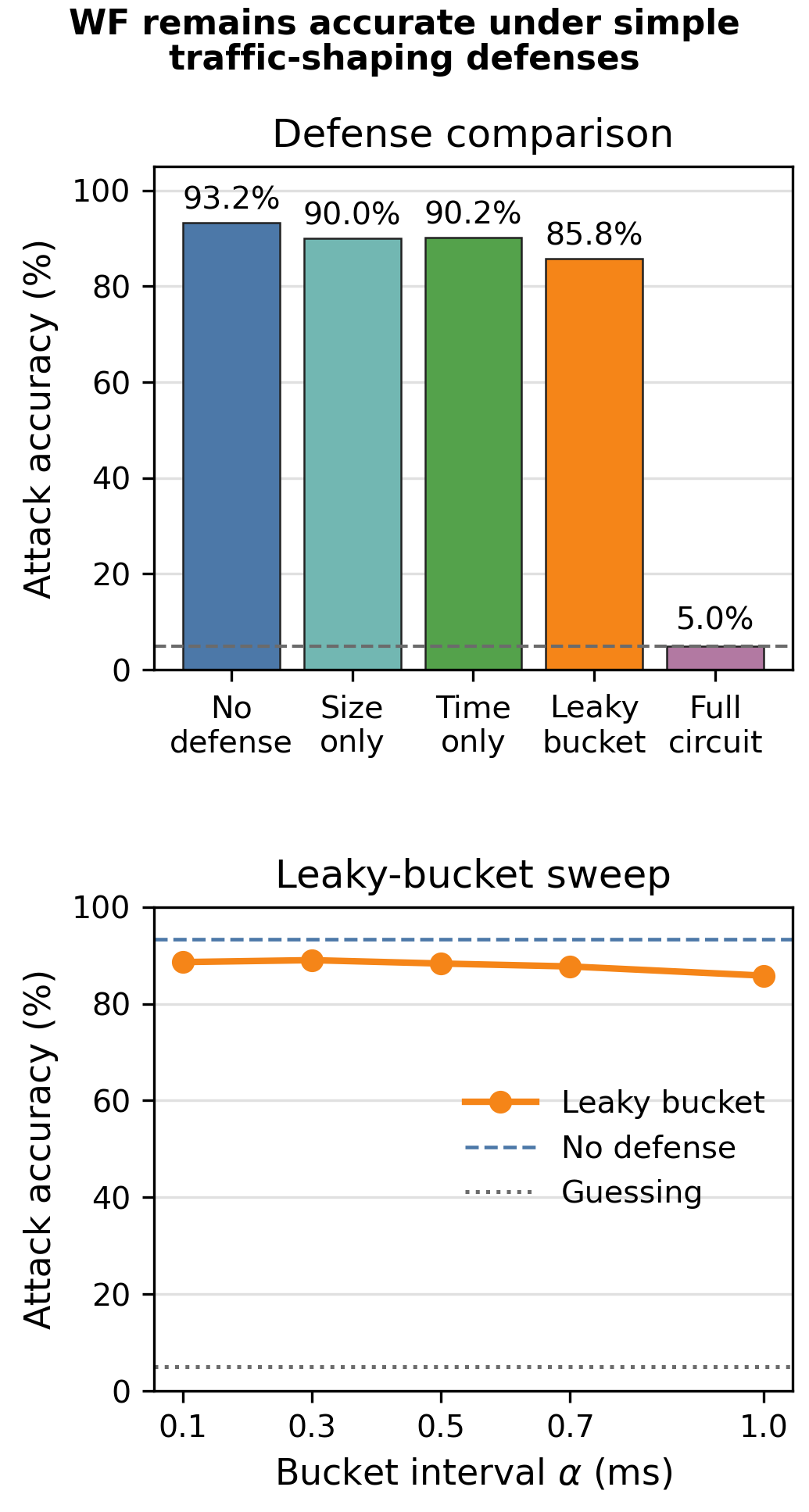} 
  \caption{Adaptive closed-world WF accuracy over 20 websites. \textbf{Top:} Size only, time only, and leaky bucket are offline ablations of \eBPFName{}. Full circuit is a live capture of \vpnName{} and matches the random-guessing baseline. \textbf{Bottom:} Sweep of the leaky-bucket minimum spacing $\alpha$ with fixed-size packets. Packet-triggered shaping remains highly fingerprintable across the tested range.}
  \label{fig:fingerprinting-accuracy}
\end{figure}

Figure~\ref{fig:fingerprinting-accuracy} shows that neither packet size nor inter-packet timing alone dominates the classifier's signal. The undefended classifier reaches 93.2\% accuracy. Fixing every packet at 1500 bytes lowers it by only 3.2 points, to 90.0\%, and flooring sub-millisecond gaps lowers it by 3.0 points, to 90.2\%. Applying both lowers accuracy to 85.8\%, still 80.8 points above the 5.0\% guessing baseline. The two channels are therefore largely redundant. Removing either one leaves enough signal in the other, and removing both still leaves most of it. In contrast, \vpnName{} reaches 5.0\%, matching uniform guessing over the 20 balanced classes.

The bottom panel of Figure~\ref{fig:fingerprinting-accuracy} sweeps $\alpha$ from 0.1 to 1.0\,ms with fixed-size packets and yields accuracies between 85.8\% and 89.0\%. The slight non-monotonicity at small $\alpha$ is not meaningful without repeated runs, and no tested interval approaches chance. Packet-level normalization thus reduces leakage while preserving the sequence-level structure the classifier relies on, including burst composition, event ordering, and the longer idle periods that a packet-triggered defense cannot fill.

The circuit reaches chance for a structural reason. Under \vpnName{}, every record is 1500 bytes and records leave on a fixed grid, so the 500-pair input is nearly identical across websites. Packet size is constant by construction, and inter-packet times vary only through scheduling jitter and occasional missed slots (\cref{subsec:vpn}). The 5.0\% result is therefore a property of this representation as much as of the defense. Features outside this input, such as packet direction and when a session starts and ends, are not evaluated here.

The two systems also differ sharply in cost. Across the 20 websites at $\Delta = 0.5$\,ms, \vpnName{} inflates transferred bytes by $7.15\times$ for an 88.2-point drop in accuracy (\cref{sec:bandwidth-inflation}). \eBPFName{} costs far less, $1.57\times$ at the same interval, because it pads only the packets the application sends and its pacing adds no traffic of its own. Yet no pacing interval in our ablation brings accuracy below 85.8\%. The property that keeps packet-triggered shaping cheap is the same one that leaves the trace learnable.


\paragraph{Limitations.} Our evaluation covers a 20-website closed world, a single classifier, and it does not encode packet direction. Open-world evaluation and stronger attacks that use direction would test whether the gap between packet-triggered shaping and the circuit holds at a larger scale. We expect the circuit's advantage to persist, since its constant-size, constant-rate output removes the features those attacks exploit, but we leave this measurement to future work.

\section{Discussion} \label{sec:discussion}
Our results separate two questions that WF defenses often conflate: how much a defense reduces accuracy and what the overhead cost is. In this section we discuss the privacy vs. performance trade-off. 

\paragraph{When to use circuits.}
Running a continuous circuit is the simplest policy but has the highest bandwidth cost. Activating it only for sensitive traffic, such as a private browsing window or a lookup for a sensitive destination, would confine costs to the riskiest periods. Activation is itself observable, however. A circuit that starts when a sensitive page is requested and stops when it finishes reproduces, in its on and off times, the very page boundaries it was meant to hide. A practical policy must therefore decouple activation from page events, for instance by starting the circuit ahead of use and holding it open for a minimum period regardless of what the user does.

\paragraph{Choosing the rate.}
\vpnName{}'s pacing interval is a performance setting rather than a privacy one. What the interval changes is the balance between speed and cost. At 0.1\,ms, the circuit carries traffic fast enough to keep the slowdown near $1.2\times$ but consumes 120\,Mbps per direction, whereas at 1.1\,ms it requires only 10.9\,Mbps but slows page loads by about $2.15\times$. The choice of interval therefore depends on how much bandwidth a user can spare rather than on how much privacy they need. 

Any fixed interval also wastes capacity whenever a page needs less than the circuit carries. At $\Delta = 0.5$\,ms, \vpnName{} consumes 24\,Mbps per direction with a throughput ceiling of about 23\,Mbps\footnote{Each 1500-byte record carries at most 1436 bytes of real traffic, and the rest is tunnel overhead (\cref{subsec:vpn}). Traffic arriving faster than this ceiling waits in the queue, which lengthens page loads.}, yet most of its records carry chaff, as the median inflation of $12.66\times$ in Table~\ref{tab:bandwidth-inflation} shows. A rate matched to each page would waste less, but a rate that tracks demand also leaks demand, which is precisely the failure of packet-triggered shaping. Earlier constant-rate defenses that adapt their rate face the same tension~\cite{cai2014cs,lu2018dynaflow}. A safer design draws the rate from a small fixed set and changes it only at coarse boundaries, so the sequence of rates reveals far less than the packet sequence it replaces. 

\paragraph{Sharing the cost.}
\vpnName{}'s cost is paid per circuit, and a median U.S. uplink sustains only two or three circuits at an inter-packet interval of 0.5\,ms. Cover traffic need not be dedicated to each user individually. A gateway that multiplexes all users of a household or organization over one circuit would fill the slots one user leaves empty with another user's traffic, so a smaller fraction of the circuit is chaff. Mix networks apply this principle across many users~\cite{piotrowska2017loopix,diaz2021nym}, and a single-hop variant would trade some per-user isolation for a much lower cost per protected user. An adversary outside the gateway would see only the aggregate circuit, while one on the local link can still see each user's individual traffic.

\paragraph{Placing circuit primitives in the network stack.}
Our results show that stack-level defenses are not enough; the limitation lies in the core primitives the stack exposes. \eBPFName{} runs at the right point but can only transform packets it is given, while \vpnName{} transmits on a schedule only because it owns a user-space tunnel. A kernel mechanism that emits a fixed-size record in every slot and fills idle slots itself would combine the deployability of an in-stack defense with the protection of a circuit. Such a mechanism could pair ETF scheduling~\cite{sanchezpalencia2018etf} with chaff generation within a queueing discipline and would allow a host to enable circuit protection for selected destinations rather than for all of its traffic.

\section{Conclusion}  \label{sec:conclusion}
WF resistance can be reframed as an entropy-shaping problem rather than an obfuscation problem.  Traffic controls along a packet-switched path transmits only when the application does, and we found that high classification accuracy survives per-packet modifications. Although moving the defense into the host stack makes it cheap and transparent, we found it insufficient: even with all packets padded to the MTU and paced at 1\,ms, a classifier trained on defended traces still reached 85.8\% accuracy. An application-independent circuit removed learnable features and reduced accuracy to chance, but resulted in a fixed cost independent of user activity. The central challenge for WF defense is therefore not how to perturb packets, but when a circuit should run, at what rate, and who pays for the traffic. We hope these results shift future defenses away from increasingly elaborate packet transformations and toward circuits that can be activated, sized, and shared.

\bibliographystyle{ACM-Reference-Format} 
\bibliography{main}

@inproceedings{10.1145/3772356.3772428, 
author = {Lavrentieva, Elisaveta and Juarez, Marc and Honda, Michio},
title = {Rethinking the Role of Network Stacks for Website Fingerprinting Defenses},
year = {2025},
isbn = {9798400722806},
publisher = {Association for Computing Machinery},
address = {New York, NY, USA},
url = {https://doi.org/10.1145/3772356.3772428},
doi = {10.1145/3772356.3772428},
booktitle = {Proceedings of the 24th ACM Workshop on Hot Topics in Networks},
pages = {254–262},
numpages = {9},
location = {UMD Campus, College Park, MD, USA},
series = {HotNets '25}
}

@inproceedings{donenfeld2017wireguard,
  author    = {Jason A. Donenfeld},
  title     = {{WireGuard}: Next Generation Kernel Network Tunnel},
  booktitle = {Proceedings of the Network and Distributed System
               Security Symposium},
  year      = {2017},
  pages     = {1--12},
  doi       = {10.14722/ndss.2017.23160}
}

@inproceedings{mesbah2007singlepage,
  author = {Mesbah, Ali and van Deursen, Arie},
  title = {Migrating Multi-page Web Applications to Single-page AJAX Interfaces},
  booktitle = {Proceedings of the 11th European Conference on Software Maintenance and Reengineering},
  year = {2007},
  pages = {181--190},
  publisher = {IEEE},
  doi = {10.1109/CSMR.2007.33}
}

@inproceedings{panchenko2011website,
  author = {Panchenko, Andriy and Niessen, Lukas and Zinnen, Andreas and Engel, Thomas},
  title = {Website Fingerprinting in Onion Routing Based Anonymization Networks},
  booktitle = {Proceedings of the 10th Annual ACM Workshop on Privacy in the Electronic Society},
  year = {2011},
  pages = {103--114},
  publisher = {Association for Computing Machinery},
  address = {New York, NY, USA},
  doi = {10.1145/2046556.2046570},
  url = {https://doi.org/10.1145/2046556.2046570}
}

@inproceedings{tor_wang,
  author = {Wang, Tao and Goldberg, Ian},
  title = {Improved Website Fingerprinting on Tor},
  booktitle = {Proceedings of the 12th ACM Workshop on Privacy in the Electronic Society},
  year = {2013},
  pages = {201--212},
  publisher = {Association for Computing Machinery},
  address = {New York, NY, USA},
  doi = {10.1145/2517840.2517851},
  url = {https://doi.org/10.1145/2517840.2517851}
}

@inproceedings{hayes2016kfingerprinting,
  author = {Hayes, Jamie and Danezis, George},
  title = {k-fingerprinting: A Robust Scalable Website Fingerprinting Technique},
  booktitle = {Proceedings of the 25th USENIX Conference on Security Symposium},
  year = {2016},
  pages = {1187--1203},
  publisher = {USENIX Association}
}

@inproceedings{sirinamdf2018,
  author = {Sirinam, Payap and Imani, Mohsen and Juarez, Marc and Wright, Matthew},
  title = {Deep Fingerprinting: Undermining Website Fingerprinting Defenses with Deep Learning},
  booktitle = {Proceedings of the 2018 ACM SIGSAC Conference on Computer and Communications Security},
  year = {2018},
  pages = {1928--1943},
  publisher = {Association for Computing Machinery},
  address = {New York, NY, USA},
  doi = {10.1145/3243734.3243768},
  url = {https://doi.org/10.1145/3243734.3243768}
}

@article{varcnn,
  author = {Bhat, Sanjit and Lu, David and Kwon, Albert and Devadas, Srinivas},
  title = {Var-CNN: A Data-Efficient Website Fingerprinting Attack Based on Deep Learning},
  journal = {Proceedings on Privacy Enhancing Technologies},
  year = {2019},
  volume = {2019},
  number = {4},
  pages = {292--310},
  doi = {10.2478/popets-2019-0070},
  url = {http://dx.doi.org/10.2478/popets-2019-0070}
}

@article{tiktok,
  author = {Rahman, Mohammad Saidur and Sirinam, Payap and Mathews, Nate and Gangadhara, Kantha Girish and Wright, Matthew},
  title = {Tik-Tok: The Utility of Packet Timing in Website Fingerprinting Attacks},
  journal = {Proceedings on Privacy Enhancing Technologies},
  year = {2020},
  volume = {2020},
  number = {3},
  pages = {5--24},
  doi = {10.2478/popets-2020-0043},
  url = {http://dx.doi.org/10.2478/popets-2020-0043}
}

@inproceedings{gong2020zero,
  author = {Gong, Jiajun and Wang, Tao},
  title = {Zero-delay Lightweight Defenses against Website Fingerprinting},
  booktitle = {29th USENIX Security Symposium (USENIX Security 20)},
  year = {2020},
  pages = {717--734},
  publisher = {USENIX Association},
  url = {https://www.usenix.org/conference/usenixsecurity20/presentation/gong}
}

@inproceedings{trafficsliver2020,
  author = {De la Cadena, Wladimir and Mitseva, Asya and Hiller, Jens and Pennekamp, Jan and Reuter, Sebastian and Filter, Julian and Engel, Thomas and Wehrle, Klaus and Panchenko, Andriy},
  title = {TrafficSliver: Fighting Website Fingerprinting Attacks with Traffic Splitting},
  booktitle = {Proceedings of the 2020 ACM SIGSAC Conference on Computer and Communications Security},
  year = {2020},
  pages = {1971--1985},
  publisher = {Association for Computing Machinery},
  address = {New York, NY, USA},
  doi = {10.1145/3372297.3423351},
  url = {https://doi.org/10.1145/3372297.3423351}
}

@inproceedings{tmwf,
  author = {Jin, Zhaoxin and Lu, Tianbo and Luo, Shuang and Shang, Jiaze},
  title = {Transformer-based Model for Multi-tab Website Fingerprinting Attack},
  booktitle = {Proceedings of the 2023 ACM SIGSAC Conference on Computer and Communications Security},
  year = {2023},
  pages = {1050--1064},
  publisher = {Association for Computing Machinery},
  address = {New York, NY, USA},
  doi = {10.1145/3576915.3623107},
  url = {https://doi.org/10.1145/3576915.3623107}
}

@inproceedings{juarez2016wtfpad,
  author    = {Juarez, Marc and Imani, Mohsen and Perry, Mike and Diaz, Claudia and Wright, Matthew},
  title     = {Toward an Efficient Website Fingerprinting Defense},
  booktitle = {Computer Security -- ESORICS 2016},
  series    = {Lecture Notes in Computer Science},
  publisher = {Springer},
  year      = {2016},
  doi       = {10.1007/978-3-319-45744-4_2}
}

@article{holland2022regulator,
  author  = {Holland, James K. and Hopper, Nicholas},
  title   = {{RegulaTor}: A Straightforward Website Fingerprinting Defense},
  journal = {Proceedings on Privacy Enhancing Technologies},
  volume  = {2022},
  number  = {2},
  pages   = {344--362},
  year    = {2022},
  doi     = {10.2478/popets-2022-0049}
}

@inproceedings{gong2022surakav,
  author    = {Gong, Jiajun and Zhang, Wuqi and Zhang, Charles and Wang, Tao},
  title     = {{Surakav}: Generating Realistic Traces for a Strong Website Fingerprinting Defense},
  booktitle = {2022 IEEE Symposium on Security and Privacy (SP)},
  pages     = {1558--1573},
  year      = {2022},
  publisher = {IEEE}
}

@article{cherubin2017alpaca,
  author  = {Cherubin, Giovanni and Hayes, Jamie and Juarez, Marc},
  title   = {Website Fingerprinting Defenses at the Application Layer},
  journal = {Proceedings on Privacy Enhancing Technologies},
  volume  = {2017},
  number  = {2},
  pages   = {186--203},
  year    = {2017},
  doi     = {10.1515/popets-2017-0023}
}

@inproceedings{smith2022qcsd,
  author    = {Smith, Jean-Pierre and Dolfi, Luca and Mittal, Prateek and Perrig, Adrian},
  title     = {{QCSD}: A {QUIC} Client-Side Website-Fingerprinting Defence Framework},
  booktitle = {31st USENIX Security Symposium (USENIX Security 22)},
  pages     = {771--789},
  year      = {2022},
  publisher = {USENIX Association}
}

@misc{torpaddingspec,
  author = {Perry, Mike and Kadianakis, George},
  title  = {Tor Padding Specification},
  howpublished = {The Tor Project},
  url    = {https://spec.torproject.org/padding-spec/circuit-level-padding.html},
  note   = {Accessed 2026-12-01}
}

@inproceedings{piotrowska2017loopix,
  author    = {Piotrowska, Ania M. and Hayes, Jamie and Elahi, Tariq and Meiser, Sebastian and Danezis, George},
  title     = {The {Loopix} Anonymity System},
  booktitle = {26th USENIX Security Symposium (USENIX Security 17)},
  pages     = {1199--1216},
  year      = {2017},
  address   = {Vancouver, BC},
  publisher = {USENIX Association}
}

@misc{diaz2021nym,
  author       = {Diaz, Claudia and Halpin, Harry and Kiayias, Aggelos},
  title        = {The {Nym} Network: The Next Generation of Privacy Infrastructure},
  howpublished = {Whitepaper, Nym Technologies SA},
  year         = {2021},
  note         = {Version 1.0}
}

@misc{ookla2026globalindex,
  author       = {Ookla},
  title        = {Speedtest Global Index: United States},
  howpublished = {Speedtest Global Index},
  year         = {2026},
  note         = {Fixed-broadband median speeds for February 2026; accessed July 16, 2026},
  url          = {https://www.speedtest.net/global-index/united-states}
}

@article{song2024seamless,
  title={Seamless Website Fingerprinting in Multiple Environments},
  author={Song, C. and Fan, Z. and Wang, H. and Martin, R.},
  journal={arXiv preprint arXiv:2407.19365},
  year={2024},
  doi={10.48550/arxiv.2407.19365}
}

@inproceedings{dingledine2004tor,
  author    = {Roger Dingledine and Nick Mathewson and Paul Syverson},
  title     = {Tor: The {Second-Generation} Onion Router},
  booktitle = {13th USENIX Security Symposium (USENIX Security 04)},
  year      = {2004},
  address   = {San Diego, CA},
  url       = {https://www.usenix.org/conference/13th-usenix-security-symposium/tor-second-generation-onion-router}
}

@techreport{sandvine2022networkinflation,
  author      = {{Sandvine}},
  title       = {Controlling Network Inflation: How to Manage Heavy Usage for Better QoE},
  institution = {Sandvine},
  year        = {2022},
  type        = {Industry Report},
  note        = {Figure 5; traffic-category data sourced from the Sandvine Global Internet Phenomena Reports 2019 and 2021},
  url         = {https://www.sandvine.com/hubfs/Sandvine_Redesign_2019/Downloads/2022/eBooks/Sandvine%20Heavy%20Usage%20eBook%2020220808.pdf}
}

@article{blackman2021scrambled,
  author  = {David Blackman and Sebastiano Vigna},
  title   = {Scrambled Linear Pseudorandom Number Generators},
  journal = {ACM Transactions on Mathematical Software},
  volume  = {47},
  number  = {4},
  pages   = {1--32},
  year    = {2021},
  doi     = {10.1145/3460772}
}

@inproceedings{deng2023ares,
  author    = {Deng, Xinhao and Yin, Qilei and Liu, Zhuotao and Zhao, Xiyuan and Li, Qi and Xu, Mingwei and Xu, Ke and Wu, Jianping},
  title     = {Robust Multi-tab Website Fingerprinting Attacks in the Wild},
  booktitle = {2023 IEEE Symposium on Security and Privacy (SP)},
  pages     = {1005--1022},
  year      = {2023},
  publisher = {IEEE},
  doi       = {10.1109/SP46215.2023.10179464}
}

@inproceedings{dyer2012peek,
  title={Peek-a-boo, i still see you: Why efficient traffic analysis countermeasures fail},
  author={Dyer, Kevin P and Coull, Scott E and Ristenpart, Thomas and Shrimpton, Thomas},
  booktitle={2012 IEEE symposium on security and privacy},
  pages={332--346},
  year={2012},
  organization={IEEE}
}

@inproceedings{cai2014cs,
  title = {{CS-BuFLO}: A Congestion Sensitive Website Fingerprinting Defense},
  author={Cai, Xiang and Nithyanand, Rishab and Johnson, Rob},
  booktitle={Proceedings of the 13th Workshop on Privacy in the Electronic Society},
  pages={121--130},
  year={2014}
}

@inproceedings{cai2014systematic,
  title={A systematic approach to developing and evaluating website fingerprinting defenses},
  author={Cai, Xiang and Nithyanand, Rishab and Wang, Tao and Johnson, Rob and Goldberg, Ian},
  booktitle={Proceedings of the 2014 ACM SIGSAC conference on computer and communications security},
  pages={227--238},
  year={2014}
}

@inproceedings{mathews2023sok,
  title={Sok: A critical evaluation of efficient website fingerprinting defenses},
  author={Mathews, Nate and Holland, James K and Oh, Se Eun and Rahman, Mohammad Saidur and Hopper, Nicholas and Wright, Matthew},
  booktitle={2023 IEEE Symposium on Security and Privacy (SP)},
  pages={969--986},
  year={2023},
  organization={IEEE}
}

@inproceedings{lu2018dynaflow,
  title={{DynaFlow}: An Efficient Website Fingerprinting Defense Based on Dynamically-Adjusting Flows},
  author={Lu, David and Bhat, Sanjit and Kwon, Albert and Devadas, Srinivas},
  booktitle={Proceedings of the 2018 Workshop on Privacy in the Electronic Society},
  pages={109--113},
  year={2018}
}

@inproceedings{hoilandjorgensen2018xdp,
  author    = {Toke H{\o}iland-J{\o}rgensen and
               Jesper Dangaard Brouer and
               Daniel Borkmann and
               John Fastabend and
               Tom Herbert and
               David Ahern and
               David Miller},
  title     = {The eXpress Data Path: Fast Programmable Packet
               Processing in the Operating System Kernel},
  booktitle = {Proceedings of the 14th International Conference on
               Emerging Networking EXperiments and Technologies},
  series    = {CoNEXT '18},
  pages     = {54--66},
  year      = {2018},
  publisher = {Association for Computing Machinery},
  address   = {New York, NY, USA},
  doi       = {10.1145/3281411.3281443},
  url       = {https://doi.org/10.1145/3281411.3281443}
}

@misc{linux2026segmentationoffloads,
  author = {{The Linux Kernel Documentation}},
  title  = {Segmentation Offloads},
  year   = {2026},
  url    = {https://docs.kernel.org/networking/segmentation-offloads.html},
  note   = {Accessed 2026-07-17}
}

@misc{linux2026checksumoffloads,
  author = {{The Linux Kernel Documentation}},
  title  = {Checksum Offloads},
  year   = {2026},
  url    = {https://docs.kernel.org/networking/checksum-offloads.html},
  note   = {Accessed 2026-07-17}
}

@inproceedings{rivest1995rc5,
  author    = {Ronald L. Rivest},
  title     = {The {RC5} Encryption Algorithm},
  editor    = {Bart Preneel},
  booktitle = {Fast Software Encryption},
  series    = {Lecture Notes in Computer Science},
  volume    = {1008},
  pages     = {86--96},
  year      = {1995},
  publisher = {Springer},
  address   = {Berlin, Heidelberg},
  doi       = {10.1007/3-540-60590-8_7},
  url       = {https://doi.org/10.1007/3-540-60590-8_7}
}

@manual{sanchezpalencia2018etf,
  author = {Jesus Sanchez-Palencia and Vinicius Costa Gomes},
  title  = {\texttt{tc-etf(8)}: Earliest TxTime First Qdisc},
  year   = {2018},
  month  = jul,
  organization = {iproute2 Project},
  url    = {https://man7.org/linux/man-pages/man8/tc-etf.8.html},
  note   = {Linux manual page; accessed 2026-07-17}
}

@manual{linux2026getrandom,
  author = {{Linux man-pages Project}},
  title  = {\texttt{getrandom(2)}: Obtain a Series of Random Bytes},
  year   = {2026},
  organization = {Linux man-pages Project},
  url    = {https://man7.org/linux/man-pages/man2/getrandom.2.html},
  note   = {Accessed 2026-07-17}
}

@misc{linux2026tuntap,
  author = {{The Linux Kernel Documentation}},
  title  = {Universal {TUN/TAP} Device Driver},
  year   = {2026},
  url    = {https://docs.kernel.org/networking/tuntap.html},
  note   = {Accessed 2026-07-17}
}

@misc{libsodium2026originalchacha,
  author = {{The libsodium Project}},
  title  = {Original {ChaCha20-Poly1305} Construction},
  year   = {2026},
  url    = {https://doc.libsodium.org/secret-key_cryptography/aead/chacha20-poly1305/original_chacha20-poly1305_construction},
  note   = {Accessed 2026-07-17}
}

@manual{linux2026timerfd,
  author = {{Linux man-pages Project}},
  title  = {\texttt{timerfd\_create(2)}: Timers That Notify via File
            Descriptors},
  year   = {2026},
  organization = {Linux man-pages Project},
  url    = {https://man7.org/linux/man-pages/man2/timerfd_create.2.html},
  note   = {Linux man-pages 6.18; accessed 2026-07-17}
}

@misc{whatwg2026htmlstandard,
  author = {{WHATWG}},
  title  = {{HTML} Standard},
  year   = {2026},
  url    = {https://html.spec.whatwg.org/},
  note   = {Living Standard; accessed 2026-07-17}
}

\end{document}